\documentclass[11pt]{article}

\usepackage[preprint]{acl}
\usepackage{times}
\usepackage{latexsym}
\usepackage[T1]{fontenc}
\usepackage[utf8]{inputenc}
\usepackage{microtype}
\usepackage{inconsolata}
\usepackage{amsmath}
\usepackage{amssymb}
\usepackage{amsthm}
\usepackage{booktabs}
\usepackage{graphicx}
\usepackage{xcolor}
\usepackage{enumitem}
\usepackage{xspace}
\usepackage{tikz}
\usetikzlibrary{arrows.meta,calc,positioning}
\usepackage{algorithm}
\usepackage{algpseudocode}

\newtheorem{proposition}{Proposition}
\newcommand{\method}{\textup{\textsc{Penumbra}}\xspace}
\newcommand{\Zlo}{Z^{\mathrm{lo}}}
\newcommand{\Zup}{Z^{\mathrm{up}}}
\newcommand{\tk}{\tilde k}

\title{Certify with Cheap Keys, Attend with Exact Ones: Shadow-Key Mass Certificates for Sparse Attention}

\author{
Junjie Luo$^{1}$,
Zixuan Gao$^{1}$,
Wenhao Tang$^{2}$,
Yutong He$^{3}$,
Sizhe Li$^{2}$,
Tianyu Ma$^{3}$,
Qing Yang$^{1}$\\
$^{1}$School of Computer Science, Chongqing University of Technology\\
$^{2}$School of Computer Science and Technology, Xi'an University of Technology\\
$^{3}$School of Computer Science, Guilin University of Electronic Technology
}

\begin{document}
\maketitle

\begin{abstract}
Sparse attention can certify the attention mass each query keeps by bounding
the mass of the keys it skips, but bounds from a summary of many keys count every
key at the summary's largest possible score, so certifying forces the exact
computation of most keys.  We present \method, which bounds skipped keys with
\emph{shadow keys}: 4-bit copies of every key with a stored error norm, giving each skipped key a score interval as wide as its quantization error.  A
branch-and-bound search over a tree of semantic chunks can split a node, sharpen
it by scoring its keys at low precision, or select a tile for exact attention,
and the certificate is deterministic and per row.  We prove that shadow bounds are
sound and tighten with each extra bit, and that every move keeps the certificate
monotone.  On Llama-3.1-8B-Instruct at $\tau=0.90$, \method computes 31.8\% of
attention exactly, against 72.6\% for tree bounds alone, and speeds up prefill
2.02$\times$, against 1.83$\times$ for DHSA at matched cost, with better quality
than DHSA on every benchmark.  Decoding from an offloaded 128K-token cache, it
keeps shadow keys on the GPU and generates 9.2 tokens/s, against 8.1
for ShadowKV, with 29\% less PCIe traffic.
\end{abstract}

\section{Introduction}
\label{sec:intro}

\begin{figure*}[t]
\centering
\resizebox{\textwidth}{!}{
\definecolor{pInk}{HTML}{2E3A59}
\definecolor{pAmb}{HTML}{E09A2B}
\definecolor{pRed}{HTML}{B23A48}
\definecolor{pGray}{HTML}{A7AFBE}
\def\fsm{\fontsize{7}{8.4}\selectfont}
\pgfmathdeclarefunction{lg}{1}{\pgfmathparse{ln(#1)/ln(2)}}
\begin{tikzpicture}[
  >=Latex, font=\sffamily,
  head/.style={anchor=west, text=pInk, font=\sffamily\small\bfseries},
  note/.style={text=pInk!80, font=\sffamily\fsm, align=left, anchor=north west},
  tick/.style={font=\sffamily\fsm, text=pInk!75},
]
\node[head] at (-1.3,3.55) {(a) Mass bounds of the frontier};
\begin{scope}[x=0.62cm]
\draw[pInk!50, line width=0.4pt] (-1,0.55) -- (6.2,0.55);
\foreach \v/\lab in {0.5/0.5,1/1,2/2,4/4,8/8,16/16,32/32,64/64} {
  \pgfmathsetmacro{\xx}{ln(\v)/ln(2)}
  \draw[pInk!50] (\xx,0.55) -- (\xx,0.49); \node[tick, anchor=north] at (\xx,0.49) {\lab};}
\node[tick, anchor=north] at (2.6,0.2) {mass of the node's keys (log scale)};
\foreach \y/\name in {3.0/{A, 8 tiles}, 2.35/{B$_1$, 2 tiles}, 1.7/{B$_2$, 2 tiles}, 1.05/{C, 16 tiles}}
  \node[tick, anchor=east] at (-1.1,\y) {\name};
\def\bar#1#2#3#4{%
  \pgfmathsetmacro{\xa}{ln(#2)/ln(2)}\pgfmathsetmacro{\xb}{ln(#3)/ln(2)}%
  \draw[#4] (\xa,#1) -- (\xb,#1);}
\bar{3.08}{6}{60}{pGray, line width=3pt}
\bar{2.43}{1}{6}{pGray, line width=3pt}
\bar{1.78}{1.5}{18}{pGray, line width=3pt}
\bar{1.13}{0.5}{8}{pGray, line width=3pt}
\bar{2.90}{38.0}{42.6}{pAmb, line width=3pt}
\bar{2.25}{2.1}{2.4}{pAmb, line width=3pt}
\bar{1.60}{9.7}{10.8}{pAmb, line width=3pt}
\bar{0.95}{2.7}{3.1}{pAmb, line width=3pt}
\node[tick, text=pAmb!80!black, anchor=west] at (5.55,2.88) {38--42.6};
\node[tick, text=pAmb!80!black, anchor=west] at (1.35,2.22) {2.1--2.4};
\node[tick, text=pAmb!80!black, anchor=west] at (3.5,1.58) {9.7--10.8};
\node[tick, text=pAmb!80!black, anchor=west] at (1.75,0.92) {2.7--3.1};
\end{scope}
\draw[pGray, line width=4pt] (-1.2,-0.22) -- (-0.9,-0.22); \node[note] at (-0.85,-0.1) {tree bound from the node's sketch};
\draw[pAmb, line width=4pt] (-1.2,-0.52) -- (-0.9,-0.52); \node[note] at (-0.85,-0.4) {shadow bound from 4-bit keys};

\node[head] at (5.0,3.55) {(b) Split, sharpen, select};
\begin{scope}[shift={(5.6,0.35)}, x=0.78cm, y=2.7cm]
\draw[->, pInk!50, line width=0.4pt] (0,0) -- (6.5,0);
\draw[->, pInk!50, line width=0.4pt] (0,0) -- (0,1.02);
\foreach \y in {0,0.5,1} {\draw[pInk!50] (0,\y) -- (-0.08,\y); \node[tick, anchor=east] at (-0.08,\y) {\y};}
\draw[pRed!70, dashed, line width=0.6pt] (0,0.8) -- (6.4,0.8);
\node[tick, text=pRed!80!black, anchor=south west] at (0.05,0.8) {target $\tau=0.80$};
\draw[pInk, line width=1.1pt] (0,0.20) -- (1,0.20) -- (1,0.23) -- (2,0.23) -- (2,0.51) -- (3,0.51) -- (3,0.55) -- (4,0.55) -- (4,0.69) -- (5,0.69) -- (5,0.77) -- (6,0.77) -- (6,0.82) -- (6.35,0.82);
\foreach \x/\v in {0.5/.20,1.5/.23,2.5/.51,3.5/.55,4.5/.69,5.5/.77,6.2/.82}
  \node[tick, anchor=south] at (\x,0) [yshift=0pt] {};
\foreach \x/\y/\v in {0.5/0.20/.20,1.5/0.23/.23,2.5/0.51/.51,3.5/0.55/.55,4.5/0.69/.69,5.5/0.77/.77}
  \node[tick, anchor=south] at (\x,\y) {\v};
\node[tick, anchor=south west] at (6.0,0.82) {.82};
\foreach \x/\n in {0.5/0,1.5/1,2.5/2,3.5/3,4.5/4,5.5/5,6.2/6}
  \node[tick, anchor=north] at (\x,-0.01) {\n};
\node[tick, rotate=90, anchor=south] at (-0.62,0.5) {certified mass $\Lambda$};
\end{scope}
\node[note, text width=5.7cm] at (5.0,-0.05)
  {move: \textcolor{pAmb!80!black}{1 sharpen A}; \textcolor{pRed!85!black}{2 select a$_1$, a$_2$};
   3 split B; \textcolor{pAmb!80!black}{4 sharpen B$_2$}, \textcolor{pRed!85!black}{select b$_3$};
   \textcolor{pAmb!80!black}{5 sharpen B$_1$ and C}; \textcolor{pRed!85!black}{6 select a$_3$}};

\node[head] at (11.05,3.55) {(c) Decoding with an offloaded cache};
\node[draw=pInk!50, fill=pInk!6, minimum width=2.1cm, minimum height=2.15cm, anchor=north west] (cpu) at (11.15,3.1) {};
\node[tick, anchor=north] at (cpu.north) {CPU memory};
\node[draw=pRed!70, fill=pRed!12, minimum width=1.6cm, minimum height=1.5cm, anchor=south] at (cpu.south) [yshift=0.12cm] {};
\node[tick, text=pRed!85!black, align=center] at ($(cpu.south)+(0,0.85)$) {all exact\\key--value\\tiles};
\node[draw=pInk!50, fill=pInk!6, minimum width=2.3cm, minimum height=2.15cm, anchor=north west] (gpu) at (14.0,3.1) {};
\node[tick, anchor=north] at (gpu.north) {GPU memory};
\node[draw=pAmb!90!black, fill=pAmb!18, minimum width=1.9cm, minimum height=0.42cm, anchor=south] (sh) at ($(gpu.south)+(0,1.18)$) {};
\node[tick, text=pAmb!70!black] at (sh) {shadow keys 13.7\%};
\node[draw=pGray, fill=pGray!25, minimum width=1.9cm, minimum height=0.3cm, anchor=south] (sk) at ($(gpu.south)+(0,0.8)$) {};
\node[tick] at (sk) {sketches 1.6\%};
\node[draw=pRed!70, fill=pRed!12, minimum width=1.9cm, minimum height=0.42cm, anchor=south] (tc) at ($(gpu.south)+(0,0.18)$) {};
\node[tick, text=pRed!85!black] at (tc) {selected tiles};
\draw[->, pRed!80, line width=0.9pt] ($(cpu.east)+(0,-0.55)$) -- ($(tc.west)+(0,0.05)$);
\node[tick, text=pRed!85!black, align=center] at (13.62,1.95) {only\\selected};
\node[note, text width=5.1cm] at (11.1,0.8) {the certificate is computed on the GPU from shadow keys and sketches; only tiles chosen for exact attention cross the bus};
\end{tikzpicture}}
\caption{\method on the toy query block of Appendix~\ref{app:example}, with
masses in arbitrary units.  \textbf{(a)}~Tree bounds computed from the sketch of a
node (gray) are wide, because every key of the node is counted at the node's
largest possible score; shadow bounds computed from the 4-bit copies of its keys
(amber) are narrow.  \textbf{(b)}~The search raises the certified mass $\Lambda$
from 0.20 to 0.82, past the target $\tau=0.80$, by sharpening nodes to shadow
bounds, splitting a node, and selecting the four tiles of highest mass for exact
attention; only seven tiles are computed exactly, and the rest are bounded at low
precision.  \textbf{(c)}~During decoding, the exact cache lives in CPU memory,
while the shadow keys, about 14\% of the cache, and the tree sketches stay on the
GPU, so the certificate needs no transfer.}
\label{fig:overview}
\end{figure*}
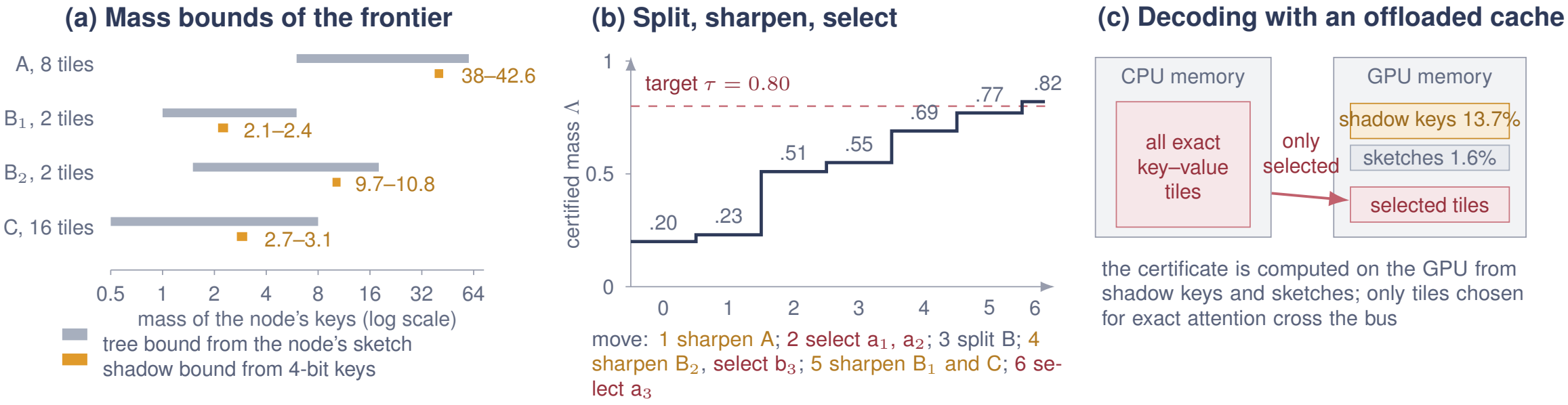

Long-context inference on a single GPU is limited by the quadratic prefill and
by a key--value cache that outgrows the device.  Dynamic sparse attention attacks
both by computing only the query--key pairs that matter
\citep{jiang2024minference,hanlab2024blocksparse,tang2024quest}.  DHSA routes each
query block to content-aware key chunks and expands the best of them into tokens
\citep{xionglong}, but like most sparse methods it works under a fixed budget and
cannot say how much attention a query loses.  A sparse method can do better if
it \emph{bounds} the attention mass of the keys it skips: the retained share of
mass is then certified from below for every query row, and the method can stop as
soon as the certificate reaches a target.

Bounds that rest on summaries of many keys are, however, loose in a systematic
way.  A summary of a set of keys, such as their mean, radius, or channel range,
yields an interval for the score of any key in the set, and the mass of the set
is then bounded above by the number of keys times the exponential of the
interval's upper end.  Every key is counted as if it scored as high as the best
possible key.  In 128 dimensions, the interval stays wide even for a tile of 64
keys, so the frontier of skipped keys keeps a large upper bound, and certifying a
target mass requires computing most keys exactly: at $\tau=0.90$ on
Llama-3.1-8B-Instruct, tree bounds alone compute 72.6\% of attention exactly and
keep only a 1.24$\times$ prefill speedup (Section~\ref{sec:main}).

\method replaces this counting with a per-key bound that is cheap to compute.
Every key gets a \emph{shadow}: a 4-bit copy, with the norm of its quantization
error stored alongside.  The score of a query with the exact key differs from its
score with the shadow by at most the query's norm times that error, so every
skipped key has its own narrow score interval, and the mass of a skipped tile is
bounded by a sum of exponentials over its keys instead of a count times a maximum
(Figure~\ref{fig:overview}a).  Low-precision scores are a fraction of the cost of
exact attention, since they need one integer matrix product and no softmax or
value product.  Precision thus becomes a second way to tighten a bound, and the
search over a tree of semantic chunks gets three moves: split a node into its
halves, sharpen it by scoring its keys at low precision, or select a tile for
exact attention (Figure~\ref{fig:overview}b).

Our contributions are:
\begin{itemize}[leftmargin=*,nosep]
  \item \textbf{Shadow-key mass bounds.}  Quantized keys with stored error norms
  give deterministic per-key score intervals, whose looseness halves with every
  extra bit and does not grow with the number of keys bounded.
  \item \textbf{A search over space and precision.}  A branch-and-bound search
  combines tree bounds for distant, low-mass regions with shadow bounds for
  promising ones, and every split, sharpen, or select keeps the certificate
  monotone.
  \item \textbf{A cost account of certificates.}  The work of a certificate is
  exact attention on the selected tiles plus low-precision scoring of the
  sharpened ones, so the target can be reached without computing most keys
  exactly.
  \item \textbf{Certified decoding over an offloaded cache.}  Shadow keys and
  sketches, about 15\% of the cache, stay on the GPU, so the certificate is
  computed locally and only tiles selected for exact attention are transferred.
\end{itemize}

\section{Preliminaries}
\label{sec:prelim}

\paragraph{Attention mass.}
For one head of dimension $d$, query $q_i$ and key $k_j$ have score
$s_{ij}=q_i^\top k_j/\sqrt d$, and $Z_i(A)=\sum_{j\in A}e^{s_{ij}}$ for a key set $A$.
A selection $R_i$ of the causal keys of query $i$ retains the mass
$m_i=Z_i(R_i)/Z_i([i])$.  Restricting softmax to $R_i$ changes the output by at most
$2(1-m_i)$ times the largest value norm, so a lower bound on $m_i$ controls the
error of the row.

\paragraph{Blocks, tiles, and chunks.}
Queries are processed in blocks of $b$ positions and keys in tiles of $b$
positions, the unit of the sparse kernel.  A boundary predictor, which we take
from DHSA \citep{xionglong}, splits the key sequence into variable-length chunks
aligned with content, rounded to tile boundaries.

\paragraph{Certificates.}
If the keys preceding a query block are partitioned into a selected set $S$,
computed exactly, and a frontier $U$ of skipped regions with upper mass bounds
$\Zup_{i,v}$, then
\begin{equation}
  \Lambda_i=\frac{Z_i(S)}{Z_i(S)+\sum_{v\in U}\Zup_{i,v}}\ \le\ m_i,
  \label{eq:lambda}
\end{equation}
where $Z_i(S)$ is known exactly from the normalizer of the online softmax
\citep{milakov2018online,dao2024flashattention2}.  The certificate is as good as the
frontier bounds.

\section{\method}
\label{sec:method}

\subsection{Tree Bounds}
\label{sec:tree}

For each key--value head, keys are organized in a tree whose roots are the
semantic chunks and whose nodes are halved, along tile boundaries, down to single
tiles.  Each node $v$ stores a sketch of its $n_v$ keys: their mean $\mu_v$, radius $r_v=\max_j\lVert k_j-\mu_v\rVert$, and, at the upper levels of the tree, where nodes are few, their channel range.  For a query $q_i$, the
Cauchy--Schwarz inequality and interval arithmetic on the channel ranges each bound $s_{ij}$ for all keys of $v$, and the intersection of the intervals,
$[\ell_{i,v},u_{i,v}]$, gives the tree bound $\Zup_{i,v}=n_ve^{u_{i,v}}$.  It costs
$O(d)$ per node and is useful for regions that are far from the query, whose
upper bound is small despite the factor $n_v$; for regions of high or uncertain
mass, the factor makes it loose.

\subsection{Shadow Keys}
\label{sec:shadow}

When a key tile is written, \method also stores its shadow: each key is quantized
to $\beta$ bits per channel with an asymmetric scale and offset per channel, shared by a group of two tiles, as in key-cache quantization \citep{liu2024kivi}, giving a dequantized
copy $\tk_j$, and the error norm $\varepsilon_j=\lVert k_j-\tk_j\rVert$ is stored,
rounded up, in 16 bits.  With $\sigma_{c}$ the quantization step of channel $c$ in the key's group, each coordinate of the error is at most $\sigma_c/2$.  For any query,
\begin{equation}
  |s_{ij}-\tilde s_{ij}|\le\eta_{ij}
  =\frac{\min\bigl(\lVert q_i\rVert\varepsilon_j,\ \tfrac12\sum_c|q_{ic}|\sigma_c\bigr)}{\sqrt d},
  \label{eq:eta}
\end{equation}
where $\tilde s_{ij}=q_i^\top\tk_j/\sqrt d$ is the shadow score.  A tile $T$ in the
frontier therefore has the \emph{shadow bounds}
\begin{equation}
  \Zlo_i(T)=\sum_{j\in T}e^{\tilde s_{ij}-\eta_{ij}},\quad
  \Zup_i(T)=\sum_{j\in T}e^{\tilde s_{ij}+\eta_{ij}}.
  \label{eq:shadow}
\end{equation}
Unlike the tree bound, the shadow bound sums the exponentials of each key's own
interval, so a tile with one strong key and many weak ones is bounded by roughly
the strong key's mass, not by the tile size times it.  Shadow scores are computed
by one low-precision matrix product per query block and tile, with no softmax and
no value product, and with log-sum-exp accumulation in 32-bit floats whose
rounding is absorbed by a slack in $\eta$ (Appendix~\ref{app:impl}).

\subsection{Searching over Space and Precision}
\label{sec:search}

The frontier holds two kinds of elements: tree nodes, bounded by their sketches,
and \emph{sharpened} tiles, bounded by their shadows.  Initially, the sink tile and
the local tiles are selected, and the frontier holds the chunk roots.  Each step
takes the frontier element with the largest upper bound and applies one move:
\begin{itemize}[leftmargin=*,nosep]
  \item \textbf{select} a sharpened tile: it is attended exactly, and its exact
  mass joins $Z_i(S)$;
  \item \textbf{split} a node with more than $t_{\max}$ tiles whose children's
  bounds sum to less than a fraction $\gamma$ of its own: the node is replaced by
  its children;
  \item \textbf{sharpen} any other node: its tiles are scored with shadow keys and
  replace it in the frontier.
\end{itemize}
The search stops when $\Lambda_i\ge\tau$ for every row of the block; if its cost,
measured as below, exceeds a cap, the block falls back to dense attention.  Selection follows mass, sharpening follows
uncertainty, and splitting is used while the tree bound still separates the
children cheaply.  Selected tiles are processed in one online softmax, so the
search can continue after the kernel has run, from the stored normalizers,
without recomputing attention.

\begin{algorithm}[t]
\caption{\method for one query block.}
\label{alg:penumbra}
\small
\begin{algorithmic}[1]
\State $S\gets\{\text{sink},\text{local tiles}\}$;\ $U\gets$ chunk roots
\While{$\min_i\Lambda_i<\tau$ \textbf{and} cost $<$ cap}
  \State $v\gets\arg\max_{u\in U}\max_i\Zup_{i,u}$
  \If{$v$ is a sharpened tile}
    \State select $v$: attend exactly; update $Z_i(S)$
  \ElsIf{$v$ has $>t_{\max}$ tiles and splitting gains $\ge1-\gamma$}
    \State replace $v$ by its children (tree bounds)
  \Else
    \State replace $v$ by its tiles (shadow bounds)
  \EndIf
  \State update $\Lambda_i$ for the rows of the block
\EndWhile
\end{algorithmic}
\end{algorithm}

\subsection{Decoding with an Offloaded Cache}
\label{sec:decode}

During decoding, \method keeps on the GPU the tree sketches, the shadow keys of
the whole context, the tail tile of recent tokens, and a cache of recently
selected exact tiles; all exact key--value tiles are kept in pinned CPU memory.
For $d=128$, 4-bit shadow keys with 16-bit error norms and per-tile scales take
70 bytes per token against 512 bytes for a 16-bit key and value, about 13.7\% of
the cache, and the sketches take about 1.6\%.  The search runs on the GPU, so the
certificate is computed without reading the CPU, and only tiles selected for
exact attention and absent from the tile cache are transferred.  New tokens fill
the tail tile, which is attended exactly; a full tail tile is quantized, sketched,
and inserted into the tree.

\begin{table*}[t]
\centering
\small
\setlength{\tabcolsep}{4pt}
\begin{tabular}{lrrrrrrr}
\toprule
Method & RULER-64K & NIAH-128K & LongBench & PG19 PPL$\downarrow$ & Exact dens. & Eff.\ dens. & Speedup \\
\midrule
Dense attention & 82.4 & 98.1 & 44.8 & 6.82 & 100\% & 100\% & 1.00$\times$ \\
Block-Sparse, 25\% & 78.3 & 91.7 & 42.6 & 7.19 & 25\% & 25\% & 2.74$\times$ \\
Quest, 25\% & 79.4 & 94.5 & 43.4 & 7.08 & 25\% & 25\% & 2.43$\times$ \\
DHSA, 25\% & 80.8 & 96.2 & 43.9 & 6.99 & 25\% & 25\% & 2.51$\times$ \\
DHSA, matched cost & 81.7 & 97.3 & 44.4 & 6.89 & 41\% & 41\% & 1.83$\times$ \\
Tree certificate only & 82.1 & 97.8 & 44.5 & 6.86 & 72.6\% & 72.6\% & 1.24$\times$ \\
\method, $\tau=0.90$ & 82.2 & 97.9 & 44.6 & 6.85 & 31.8\% & 41.0\% & 2.02$\times$ \\
\bottomrule
\end{tabular}
\caption{Main results on Llama-3.1-8B-Instruct.  Speedup is in time to first
token over dense attention, on 100 RULER-64K inputs at batch size 1.  Exact and
effective densities are measured on RULER-64K.  Effective density is
$\rho_e+0.15\rho_s$; for \method, $31.8\%+0.15\cdot61.4\%=41.0\%$.  DHSA at matched
cost runs at the effective density of \method.  Among the sparse methods, \method
has the best accuracy and perplexity on every benchmark.}
\label{tab:main}
\end{table*}

\section{Analysis}
\label{sec:analysis}

\paragraph{Soundness.}
Shadow bounds can be mixed freely with tree bounds and exact masses.

\begin{proposition}[Soundness]
\label{prop:sound}
For every query and key, $|s_{ij}-\tilde s_{ij}|\le\eta_{ij}$, so
$\Zlo_i(T)\le Z_i(T)\le\Zup_i(T)$ for every tile.  For any partition of the
preceding keys into selected tiles, tree nodes, and sharpened tiles, the
certificate of Equation~\ref{eq:lambda} with the corresponding upper bounds
satisfies $\Lambda_i\le m_i$ for every row.
\end{proposition}

\noindent\textit{Proof.}
$s_{ij}-\tilde s_{ij}=q_i^\top(k_j-\tk_j)/\sqrt d$, which the Cauchy--Schwarz
inequality bounds by $\lVert q_i\rVert\varepsilon_j/\sqrt d$ and the coordinatewise
error bound by $\frac12\sum_c|q_{ic}|\sigma_c/\sqrt d$; both hold, so their minimum
does.  Exponentiating and summing gives the tile bounds.  Every frontier element
then has an upper bound on its mass, and the certificate is a lower bound on
$m_i$ as in the Preliminaries, since the diagonal tile only adds retained
mass.\hfill$\square$

\paragraph{Tightness.}
The looseness of a shadow bound depends on the quantization error only.

\begin{proposition}[Tightness]
\label{prop:tight}
If every frontier element of row $i$ is a sharpened tile and
$\eta_i=\max_{j\in U}\eta_{ij}$, then
\[
\Lambda_i\ \ge\ \frac{\tilde m_i}{\tilde m_i+(1-\tilde m_i)e^{2\eta_i}},
\]
where $\tilde m_i$ is the true retained share of the preceding keys.  With uniform
$\beta$-bit quantization, $\eta_i\le\frac12\sum_c|q_{ic}|\sigma_c/\sqrt d$ and $\sigma_c$
halves with every extra bit.
\end{proposition}

\noindent\textit{Proof.}
For a sharpened tile, $\Zup_i(T)\le e^{2\eta_i}\sum_je^{\tilde s_{ij}-\eta_{ij}}\le e^{2\eta_i}Z_i(T)$
by Proposition~\ref{prop:sound}.  Writing $a=Z_i(S)$ and $c=Z_i(U)$,
$\Lambda_i\ge a/(a+ce^{2\eta_i})$, which is the stated bound with $\tilde m_i=a/(a+c)$.
A $\beta$-bit uniform quantizer over a fixed range has step proportional to
$2^{-\beta}$.\hfill$\square$

\noindent
A tree bound over $n$ keys satisfies the same inequality with $e^{2\eta}$ replaced
by $n$ times the exponential of the node's score width, because every key is
counted at the upper end; a shadow bound has no such factor, and its width is
fixed by the bit width rather than by the spread of the keys.  The certificate is
therefore close to the true mass whenever the frontier has been sharpened, and the
remaining question is what sharpening costs.

\paragraph{Monotone search.}
The three moves never undo progress.

\begin{proposition}[Monotone search]
\label{prop:mono}
Splitting a node, sharpening a node, and selecting a sharpened tile each leave
every $\Lambda_i$ unchanged or larger.  The search ends after at most as many moves
as the tree has nodes plus tiles, and if every tile is selected, $\Lambda_i=1$.
\end{proposition}

\noindent\textit{Proof sketch.}
Children's score intervals are intersected with their parent's, so splitting does
not increase the frontier bound, and a node's tree bound counts each key at an
upper end at least as large as the key's shadow interval allows, provided the
shadow interval is also intersected with the node's interval, which \method does;
so sharpening does not increase the frontier bound either.  Selecting a tile moves
a mass $Z\le\Zup$ from the frontier to the numerator, and
$(a+Z)/(a+Z+B-\Zup)\ge a/(a+B)$ for $Z\le\Zup$.  Each node is split or sharpened at
most once and each tile selected at most once.  Appendix~\ref{app:proofs} gives the
details.\hfill$\square$

\paragraph{Cost of a certificate.}
Let $\rho_e$ denote the fraction of query--key pairs computed exactly and $\rho_s$ the share
scored with shadow keys.  Relative to dense attention, a certified block costs
about $\rho_e+\kappa\rho_s$ plus the search, where $\kappa$ is the cost of shadow
scoring relative to exact attention on the same pairs.  An exact tile needs two
16-bit matrix products and a softmax, and a shadow tile one 4-bit product, so
$\kappa\approx1/8$ when 4-bit tensor operations run at four times the 16-bit rate;
the measured value at 4 bits is $\kappa_4=0.15$ (Section~\ref{sec:setup}).  A bound from summaries
alone keeps $\rho_e$ high whenever the frontier stays loose; shadow bounds let the search keep $\rho_e$ near the share of pairs whose mass
the target actually needs and pay $\kappa\rho_s$ for the certainty about the rest.
In Figure~\ref{fig:overview}, seven of 31 tiles are computed exactly and 28 are
sharpened, about $7+0.15\cdot28=11.2$ tile equivalents.

\paragraph{Decoding transfers.}
With an offloaded cache, the certificate reads only GPU-resident data, so the
bytes transferred per step are those of the selected exact tiles that miss the
tile cache.  The transfer volume is therefore governed by $\rho_e$, not by the
looseness of the bounds.

\section{Experiments}
\label{sec:experiments}

\subsection{Setup}
\label{sec:setup}

\paragraph{Model and hardware.}
We use Llama-3.1-8B-Instruct \citep{dubey2024llama} on one A100-80GB GPU.

\paragraph{Configuration.}
Tiles have 64 tokens, shadow keys have 4 bits, and the target is $\tau=0.90$.  The
sink tile and two local tiles are always selected.  A query block whose cost exceeds 80\% of dense work falls back to dense
attention.

\paragraph{Cost coefficient.}
For $\beta$-bit shadow keys, $\kappa_\beta$ is the time of the shadow-bound kernel
divided by the time of the exact-attention kernel on the same query--key pairs;
it includes unpacking, dequantization, the integer products, and the
accumulation of both bounds, but not the tree search.  At the default 4-bit
operating point, $\kappa_4=0.15$.  In the bit-width sweep, effective density uses
a separately benchmarked $\kappa_\beta$ for each format.

\paragraph{Benchmarks.}
We report accuracy on RULER at 64K tokens \citep{hsiehruler}, needle retrieval at
128K tokens \citep{kamradt2023needle}, and LongBench \citep{bai2023longbench} at
its native lengths, truncated to 64K tokens when longer, and perplexity on PG19
\citep{rae2020compressive} over fixed 64K-token windows, without concatenating
documents.  TTFT is measured on 100 RULER-64K inputs at batch size 1.

\paragraph{Baselines.}
We compare with dense attention computed by FlashAttention-2
\citep{dao2024flashattention2}; block-sparse attention \citep{hanlab2024blocksparse},
Quest \citep{tang2024quest}, and DHSA \citep{xionglong}, each at 25\% density;
DHSA at matched cost, whose density equals the effective density of \method; and
a tree certificate, which runs the same search with tree bounds only.  For
decoding, we compare with dense attention over the offloaded cache, InfLLM
\citep{xiao2024infllm}, Quest at 25\% density, and ShadowKV \citep{sun2025shadowkv}.

\paragraph{Metrics.}
\emph{Exact density} $\rho_e$ is the share of causal query--key pairs computed
exactly, and \emph{effective density} is $\rho_e+\kappa_\beta\rho_s$, where $\rho_s$ is the
share scored with shadow keys; since only sharpened tiles can be selected, the
two shares overlap.  Effective density leaves out the priority queue and the tree
metadata, whose cost appears only in the time to first token (TTFT), so the TTFT
speedup over dense attention is not the reciprocal of effective density.  The
\emph{certificate} is the mean of $\Lambda_i$ and the \emph{true retained mass} the
mean of $m_i$.  Both are measured on RULER-64K over a stratified sample of
3,276,800 query--head rows (100 prompts, 256 positions, 16 layers, 8 heads), for
each of which $m_i$ is recomputed with dense attention; a \emph{violation} is a row
with $\Lambda_i>m_i$.

\begin{table}[t]
\centering
\small
\begin{tabular}{lr}
\toprule
Quantity & Value \\
\midrule
Mean certificate $\Lambda_i$ & 90.4\% \\
Mean true retained mass $m_i$ & 95.0\% \\
Exact density $\rho_e$ & 31.8\% \\
Shadow-scored density $\rho_s$ & 61.4\% \\
Dense-fallback blocks & 0.6\% \\
Detected certificate violations & 0 \\
Shadow keys (share of the exact cache) & 13.7\% \\
Tree sketches (share of the exact cache) & 1.6\% \\
\bottomrule
\end{tabular}
\caption{Operating point of \method at $\tau=0.90$ on RULER-64K.  The certificate,
retained mass, and violations are measured on 3,276,800 sampled rows.}
\label{tab:operating}
\end{table}

\subsection{Main Results}
\label{sec:main}

Table~\ref{tab:main} gives the results.  At matched cost, \method is more
accurate than DHSA by 0.5 points on RULER-64K, 0.6 on NIAH-128K, and 0.2 on
LongBench, with perplexity 6.85 against 6.89, and its prefill is faster,
2.02$\times$ against 1.83$\times$.  Against the tree
certificate, which reaches the same target, \method keeps the same accuracy
(within 0.1 points) while computing 31.8\% of attention exactly instead of
72.6\%, which raises the speedup from 1.24$\times$ to 2.02$\times$.  \method
stays within 0.2 points of dense attention on the three accuracy benchmarks.
The fixed-budget methods at 25\% density are faster, up to 2.74$\times$ for
block-sparse attention, but lose 1.6--4.1 points on RULER-64K and 1.9--6.4 on
NIAH-128K against dense attention and give no certificate.

\subsection{Certificate Tightness}
\label{sec:tight-results}

Table~\ref{tab:operating} describes the operating point.  The mean certificate is
90.4\%, just above the target, while the true retained mass is 95.0\%, so the
certificate underestimates the kept mass by 4.6 points on average.  None of the 3,276,800 sampled rows violates its certificate, as
Proposition~\ref{prop:sound} requires.  The search scores 61.4\% of the pairs with
shadow keys and computes 31.8\% exactly, and the 38.6\% never scored with shadow
keys are bounded by the tree or lie in the always-selected sink and local tiles.
Only 0.6\% of the query blocks fall back to dense attention.  The shadow keys and tree sketches take 13.7\% and 1.6\% of the exact
cache, matching the accounting of Section~\ref{sec:decode}.

\subsection{Bit Width and the Search}
\label{sec:bits}

Table~\ref{tab:bits} varies the bit width of the shadow keys.  Two bits halve
the shadow memory but widen the intervals so much that the search computes
58.7\% of attention exactly, 8.4\% of the blocks fall back to dense attention,
and the speedup drops to 1.39$\times$.  Exact density falls with every extra bit,
as Proposition~\ref{prop:tight} predicts, but more slowly beyond four bits: from
31.8\% at 4 bits to 25.2\% at 6 and 22.9\% at 8.  The cost coefficient grows with the bit width, from
$\kappa_2=0.11$ to $\kappa_4=0.15$, and then jumps to $\kappa_6=0.25$, since 6-bit
keys have no native kernel, and to $\kappa_8=0.31$, since the 8-bit kernel has
lower throughput than the 4-bit one.  Effective density is therefore lowest at 6
bits, 39.8\% against 41.0\% at 4, yet the speedup is highest at 4 bits,
2.02$\times$ against 1.91$\times$ and 1.78$\times$; the wider formats also take 19.9\% and 26.2\% of the cache in GPU memory
against 13.7\%.  We therefore use 4 bits.

\begin{table}[t]
\centering
\small
\setlength{\tabcolsep}{3pt}
\begin{tabular}{rrrrrrrr}
\toprule
Bits & $\kappa_\beta$ & Mem. & Exact & Shadow & Eff. & Fallb. & Speedup \\
\midrule
2 & 0.11 & 7.4 & 58.7 & 68.9 & 66.3 & 8.4 & 1.39$\times$ \\
3 & 0.13 & 10.5 & 41.9 & 64.8 & 50.3 & 2.1 & 1.72$\times$ \\
4 & 0.15 & 13.7 & 31.8 & 61.4 & 41.0 & 0.6 & 2.02$\times$ \\
6 & 0.25 & 19.9 & 25.2 & 58.3 & 39.8 & 0.2 & 1.91$\times$ \\
8 & 0.31 & 26.2 & 22.9 & 56.1 & 40.3 & 0.1 & 1.78$\times$ \\
\bottomrule
\end{tabular}
\caption{Bit width of the shadow keys at $\tau=0.90$ on RULER-64K.  Mem.\ is the
shadow-key memory as a share of the exact cache, in percent; Exact, Shadow, and Eff.\ are
exact, shadow-scored, and effective densities in percent, with effective density
$\rho_e+\kappa_\beta\rho_s$ for the measured $\kappa_\beta$ of each format; Fallb.\ is the percentage of
dense-fallback blocks; speedup is in TTFT over dense attention.}
\label{tab:bits}
\end{table}

\subsection{Decoding with an Offloaded Cache}
\label{sec:decode-results}

\begin{table}[t]
\centering
\small
\setlength{\tabcolsep}{4pt}
\begin{tabular}{lrrrr}
\toprule
Method & tok/s & PCIe (GB/s) & TPOT & Certificate \\
\midrule
Dense offload & 1.5 & 25.1 & 667\,ms & exact \\
InfLLM & 5.1 & 18.7 & 196\,ms & none \\
Quest, 25\% & 5.7 & 22.8 & 175\,ms & none \\
ShadowKV & 8.1 & 13.2 & 123\,ms & none \\
\method & 9.2 & 9.4 & 109\,ms & 90\% mass \\
\bottomrule
\end{tabular}
\caption{Decoding 256 tokens from a 128K-token context at batch size 1, with the
exact cache in CPU memory and a 4GB exact-tile cache on the GPU.  TPOT is the
median time per output token.}
\label{tab:decode}
\end{table}

Table~\ref{tab:decode} decodes 256 tokens from a 128K-token context at batch size
1, with the exact cache in CPU memory and a 4GB GPU cache of exact tiles.
\method generates 9.2 tokens per second, against 8.1 for ShadowKV, the fastest
baseline, and 1.5 for dense attention over the offloaded cache, and its median
time per token is 109\,ms against 123\,ms.  It also moves the least data over
PCIe, 9.4GB/s against 13.2GB/s for ShadowKV, and it is the only sparse method
whose output carries a certificate.  The decode exact density is 30.6\% and the
tile cache hits 80.4\% of the time, so about $0.306\times0.196\approx6.0\%$ of the
cache should cross the bus per token; the measured traffic, about 1.0GB per token
against 16.7GB for dense offloading, is 6.1\%, in line with the accounting of
Section~\ref{sec:analysis}.

\subsection{Ablations}
\label{sec:ablation}

\begin{table}[t]
\centering
\small
\setlength{\tabcolsep}{2.5pt}
\begin{tabular}{lrrrr}
\toprule
Configuration & Exact & Eff. & Speedup & RULER \\
\midrule
\method & 31.8\% & 41.0\% & 2.02$\times$ & 82.2 \\
Tree only & 72.6\% & 72.6\% & 1.24$\times$ & 82.1 \\
Shadow only, no tree & 30.9\% & 45.9\% & 1.75$\times$ & 82.2 \\
Group error norm & 39.7\% & 49.4\% & 1.70$\times$ & 82.1 \\
No coordinatewise term & 36.2\% & 45.8\% & 1.83$\times$ & 82.1 \\
Uniform chunks & 34.6\% & 43.9\% & 1.92$\times$ & 82.0 \\
No split & 35.9\% & 47.3\% & 1.79$\times$ & 82.1 \\
\bottomrule
\end{tabular}
\caption{Ablations at $\tau=0.90$ on RULER-64K.  Exact and Eff.\ are exact and
effective densities; speedup is in TTFT over dense attention.}
\label{tab:ablation}
\end{table}

Table~\ref{tab:ablation} removes one component at a time; every variant meets the
same target, and RULER-64K accuracy stays between 82.0 and 82.2.  Without shadow
keys, exact density more than doubles, to 72.6\%, and the speedup falls to
1.24$\times$.  Without the tree, every tile is sharpened: exact density is slightly
lower, 30.9\%, but effective density rises to 45.9\% and the speedup falls to
1.75$\times$, so tree bounds pay for themselves by sparing distant regions from
low-precision scoring.  Replacing per-key error norms with one norm per group
raises exact density to 39.7\% and costs the most speed among the shadow-key
variants, 1.70$\times$.  Dropping the coordinatewise term of
Equation~\ref{eq:eta} raises exact density to 36.2\% (1.83$\times$), uniform chunks
instead of semantic ones to 34.6\% (1.92$\times$), and removing the split move to
35.9\% with effective density 47.3\% (1.79$\times$), since nodes are then sharpened
whole.

\section{Related Work}
\label{sec:related}

\paragraph{Sparse prefill.}
MInference selects structured patterns per head \citep{jiang2024minference},
block-sparse attention selects fixed blocks \citep{hanlab2024blocksparse},
SeerAttention learns a block gate \citep{gao2024seerattention}, FlexPrefill adapts
patterns and budgets to the input \citep{lai2025flexprefill}, and XAttention scores
blocks by antidiagonal sums \citep{xu2025xattention}.  DHSA routes query blocks to
content-aware chunks with length-normalized pooled scores under a fixed budget
\citep{xionglong}.  \method keeps DHSA's chunks as tree roots and adds certified
stopping, with bounds that do not depend on pooled scores.

\paragraph{Decode-time selection and offloading.}
Quest bounds page scores with channel-wise minima and maxima \citep{tang2024quest},
InfLLM retrieves memory units from CPU memory \citep{xiao2024infllm}, ShadowKV keeps
low-rank keys on the GPU and offloads values \citep{sun2025shadowkv},
RetrievalAttention and MagicPIG retrieve or sample keys
\citep{liu2024retrievalattention,chen2025magicpig}, and InfiniGen prefetches
predicted entries \citep{lee2024infinigen}.  These methods select without a
certificate.

\paragraph{Low-precision proxies for attention.}
Loki ranks keys in a low-dimensional subspace \citep{singhania2024loki}, KIVI
quantizes the key--value cache to two bits \citep{liu2024kivi}, RaBitQCache
estimates attention weights from randomly rotated binary keys with an unbiased
estimator and an error bound \citep{li2026rabitqcache}, Fathom scans 4-bit keys at a
per-query read depth to rank keys over an offloaded cache
\citep{kalyanarangan2026fathom}, and PQ-HSA reuses product-quantized scores for
selection and an approximate background term \citep{shao2026pqhsa}.  These proxies
rank or estimate; \method uses low-precision keys to \emph{bound}, deterministically
and per row, the mass of what it skips, and combines them with tree bounds so that
distant regions are not scored at all.

\paragraph{Bound-based search.}
Ball and cone trees prune maximum inner-product search \citep{ram2012mips}.
\method bounds sums of exponentials rather than maxima and couples them with the
exact normalizers of the online softmax \citep{milakov2018online}.

\section{Conclusion}
\label{sec:conclusion}

A mass certificate for sparse attention is only as cheap as the bounds on what it
skips.  \method bounds skipped keys with their 4-bit shadows, which removes the
counting factor that makes summary bounds loose, and searches over both space and
precision, splitting distant regions with tree bounds and sharpening promising ones
with shadow bounds.  The certificate stays deterministic and per row, its cost
separates into exact work and low-precision scoring, and during decoding it is
computed from GPU-resident data so that only selected tiles are transferred.  At $\tau=0.90$ on Llama-3.1-8B-Instruct, this cuts
exact attention from 72.6\% to 31.8\% of the pairs relative to tree bounds alone
and gives a 2.02$\times$ prefill speedup with quality within 0.2 points of dense
attention; in decoding from an offloaded cache, it is faster than
ShadowKV while moving 29\% less data over PCIe.

\section*{Limitations}

Shadow keys add about 14\% of the cache in GPU memory during decoding and a
low-precision pass over the sharpened tiles; their benefit depends on hardware
that runs low-precision products much faster than 16-bit ones.  The certificate
bounds retained mass, not the error of the output.  Keys with outlier channels
enlarge the quantization step of their group, which widens the shadow intervals of
all its keys, and the search must then select such tiles exactly.

\bibliography{refs}

\newpage
\appendix

\section{Worked Example}
\label{app:example}

This appendix recomputes Figure~\ref{fig:overview}.  A query block has 31 key tiles
before it, the target is $\tau=0.80$, and masses are in arbitrary units.

\paragraph{Start.}
The sink and two local tiles are selected with exact mass 24.  The frontier holds
node A (8 tiles) with tree bound $[6,60]$, node B (4 tiles) with $[2,30]$, and node C
(16 tiles) with $[0.5,8]$, so $\Lambda=24/(24+60+30+8)=0.20$.

\paragraph{Moves.}
\begin{enumerate}[leftmargin=*,nosep]
  \item Sharpen A: its tiles' shadow bounds sum to $[38.0,42.6]$, with upper bounds
  20.5, 9.8, and 4.1 for its three strongest tiles $a_1,a_2,a_3$ and 8.2 for the other
  five: $\Lambda=24/(24+42.6+30+8)=0.23$.
  \item Select $a_1$ and $a_2$, with exact masses 19.8 and 9.5:
  $\Lambda=53.3/(53.3+12.3+30+8)=0.51$.
  \item Split B into $B_1$ with tree bound $[1,6]$ and $B_2$ with $[1.5,18]$:
  $\Lambda=53.3/(53.3+12.3+6+18+8)=0.55$.
  \item Sharpen $B_2$, whose tiles $b_3$ and $b_4$ have shadow upper bounds 9.6 and
  1.2, and select $b_3$, with exact mass 9.1:
  $\Lambda=62.4/(62.4+12.3+6+1.2+8)=0.69$.
  \item Sharpen $B_1$ and C, with shadow upper bounds 2.4 and 3.1:
  $\Lambda=62.4/(62.4+12.3+2.4+1.2+3.1)=0.77$.
  \item Select $a_3$, with exact mass 3.9: the remaining upper bound of A is
  $12.3-4.1=8.2$, and $\Lambda=66.3/(66.3+8.2+2.4+1.2+3.1)=0.82\ge\tau$.
\end{enumerate}

\paragraph{Cost and truth.}
Seven tiles are computed exactly, the sink, two local tiles, $a_1$, $a_2$, $a_3$, and
$b_3$, and the other 28 are sharpened.  With $\kappa_4=0.15$, the block costs about
$7+0.15\cdot28=11.2$ tile equivalents out of 31.  The skipped tiles have exact masses 6.0
for A's other five, 1.0 for $b_4$, 2.1 for $B_1$, and 2.8 for C, each within its shadow
bounds, so the true retained mass is $66.3/(66.3+11.9)=0.85$.  With tree bounds
alone, B$_1$ and C keep their bounds 6 and 8; one way to reach the target then selects all of A and B$_2$, for $\Lambda=73.3/(73.3+6+8)=0.84$ with 13 exact tiles, against 11.2 tile equivalents here.

\section{Shadow Keys and Kernels}
\label{app:impl}

\paragraph{Format.}
Keys are quantized in groups of two 64-token tiles, with a 16-bit scale and offset per channel and group and a 4-bit code per coordinate; for $d=128$, the scales and offsets add 4 bytes per token, the codes 64, and the error norm 2, for 70 bytes against 512 for a 16-bit
key and value, or 13.7\%. The tree sketches store a mean, a radius, and a size per node, fewer than $2(d+2)$ values per tile, which is about 1.6\% of the cache; channel ranges are kept only for chunk roots and their children. The error norm is computed from the exact key and rounded up to
the next representable 16-bit value, so the stored $\varepsilon_j$ is never smaller
than the true error.

\paragraph{Shadow scoring.}
For a query block and a tile, the kernel multiplies the block's queries, quantized
to 8 bits, by the 4-bit codes with integer accumulation, applies scales and
offsets, and adds the error of the query quantization to $\eta_{ij}$, bounded in the
same way as that of the keys.  It then accumulates $\log\Zlo_i(T)$ and
$\log\Zup_i(T)$ with log-sum-exp in 32-bit floats, and the upper bound is multiplied
by $1+2^{-20}$ to cover rounding.  The kernel writes two numbers per row and tile
and never forms attention probabilities.

\paragraph{Search state.}
The frontier is a priority queue per query block keyed by the largest row-wise
upper bound, and $\Lambda_i$ is updated per row with the change in the frontier sum.
Shadow intervals are intersected with the interval of the node they refine, which
Proposition~\ref{prop:mono} requires.

\section{Proofs}
\label{app:proofs}

\paragraph{Proposition~\ref{prop:mono}.}
Let the frontier upper bound of row $i$ be $B=\sum_{v\in U}\Zup_{i,v}$ and the selected
mass $a=Z_i(S)$, so $\Lambda_i=a/(a+B)$, which increases in $a$ and decreases in $B$.
\emph{Split:} each child's interval is intersected with the parent's, so its upper
end is at most $u_{i,v}$, and the children's sizes sum to $n_v$; the children's bounds
therefore sum to at most $n_ve^{u_{i,v}}$, and $B$ does not increase.  \emph{Sharpen:}
each key $j$ of node $v$ receives the upper end $\min(\tilde s_{ij}+\eta_{ij},u_{i,v})\le
u_{i,v}$, so the sum over the node's keys is at most $n_ve^{u_{i,v}}$, and $B$ does not
increase.  \emph{Select:} a sharpened tile with bound $\Zup$ and exact mass
$Z\le\Zup$ changes $\Lambda_i$ to $(a+Z)/(a+Z+B-\Zup)$, and
$(a+Z)(a+B)-a(a+Z+B-\Zup)=ZB+a\Zup\ge0$.  Every node is split or sharpened at most
once, since both remove it from the frontier, and every tile is selected at most
once, which bounds the number of moves.  When every tile is selected, $U$ is empty
and $\Lambda_i=1$.

\end{document}